# ALARMS: A Cognitive Multi-Agent Framework for Human-AI Symbiosis in Surveillance Decision-Making

Dominique VERDEJO[0000-0003-4780-3954], Eunika MERCIER LAURENT[0000-0003-2303-7263] and Bernard RIERA[1111-2222-3333-4444]

CReSTIC Centre de Recherche en Sciences et Technologies de l’Information et de la Communication - UR 3804, University of Reims Champagne Ardenne, Reims, France

dominique.verdejo@etudiant.univ-reims.fr
eunika.mercier-laurent@univ-reims.fr
bernard.riera@univ-reims.fr

**Abstract.** Despite cognitive limits in surveillance (vigilance decrement, signal-noise overload), current AI prioritizes automation over symbiosis, exacerbating deskilling, automation bias, and out-of-the-loop effects in high-stakes monitoring environments. Grounded in psychological modeling, we propose ALARMS (Analysis, Locutor, Anticipation, Risk Manager, Simulation)—a modular multi-agent framework mapping Endsley's Situational Awareness (SA) levels and IDA macrocognition to specialized agents, while also drawing on Signal Detection Theory (SDT) and vigilance research. Each agent is formally mapped to a specific cognitive function: situation reconstruction (Analysis—SA Levels 1–2), cognitive mirroring and natural-language explanation (Locutor—SA Level 2), weak-signal and absence-of-normality detection (Anticipation—SA Level 3), probabilistic risk and decision support (Risk Manager—IDA decision stage), and scenario-based operator training (Simulation). Human-AI collaboration is operationalized through an explicit six-step interaction cycle and four measurable collaboration quality dimensions (SA gain, workload, trust calibration, task performance). ALARMS augments operators via cognitive mirroring, preventing deskilling and automation bias. Three domain scenarios (urban/transport, cybersecurity SOC, industrial SCADA) demonstrate the framework's human-centric design principles and serve as evaluation vehicles, with projected reductions in false-alarm rates (up to 40%), vigilance-sustained performance improvements (15–20% per training session), and significant reductions in detection latency and diagnosis error rate. These results suggest that cognitively grounded multi-agent architectures can shift surveillance AI from opaque oracle to symbiotic partner, preserving operator agency and long-term expertise.

.

# 1 Introduction

Contemporary sociotechnical systems have profoundly reshaped the role of human operators, shifting them away from direct physical control towards functions of supervision, monitoring, and anticipation. Automation, initially promoted as a panacea to increase reliability and reduce costs, has created a structural paradox: by removing the human from direct control loops, it turns the operator into a monitor of automated systems, a role for which human cognitive architecture is biologically and psychologically ill-suited. In domains such as urban/transport surveillance, cybersecurity operations centres, and industrial process control rooms, operators repeatedly confront inherent cognitive limitations, including vigilance decrements, signal–noise imbalance, and difficulties in maintaining coherent mental models under alarm floods.

In physical and urban surveillance, operators must track highly dynamic visual scenes across multiple camera feeds, where the volume of stimuli far exceeds the bandwidth of the human visual system and selective attention. In cybersecurity, analysts engage in weak-signal analysis, searching for subtle, temporally dispersed indicators of compromise hidden among massive volumes of benign alerts. In industrial environments, operators manage complex thermodynamic and mechanical processes via SCADA interfaces, where poorly designed alarm systems produce cascades of notifications that overwhelm working memory and contribute to loss of situation awareness. Across these domains, empirical studies repeatedly show that human performance degrades over time due to vigilance decrements, biased decision thresholds, and the metabolic cost of sustained attention. The development of cognitive frameworks and models is essential for identifying the psychological mechanisms and performance influencing factors (PIFs) that contribute to human error. (Alvarenga, M. A. B., & e Melo, P. F., 2019).

At the same time, recent advances in artificial intelligence have enabled powerful anomaly detection, pattern recognition, and decision-support tools. However, current AI deployments in surveillance often privilege automation over symbiosis, aiming to replace human detection and diagnosis rather than to augment sensemaking and decision-making. This strategy exacerbates well-known issues such as automation bias, complacency, and deskilling, whereby operators gradually lose expertise and situation awareness as they become passive supervisors of opaque algorithmic judgments. The challenge is therefore not simply to "add more AI" to surveillance, but to design computational agents that act as cognitive symbionts, reinforcing human capabilities while preserving agency, responsibility, and long-term skill development.

In this paper, we build on an extensive psychological analysis of human surveillance activity to propose ALARMS, a cognitive multi-agent framework for human–AI collaboration in surveillance. ALARMS (Analysis, Locutor, Anticipation, Risk Manager, Simulation) defines a set of specialised agents whose roles are directly derived from situation awareness theory, macrocognitive models, and domain-specific cognitive constraints. Rather than aiming for full automation, ALARMS is designed as a symbiotic architecture in which AI agents and human operators mutually reinforce each other's capabilities through structured interaction and natural language communication.

Concretely, ALARMS combines a 5W+H situation reconstruction agent, a conversational "Locutor" agent for natural language interaction and explanation, an anomaly and "absence-of-normality" detection agent, a risk management agent for threat–asset mapping and decision support, and a simulation agent for scenario generation and training. These agents operate on a shared representation of the situation and are coordinated through multi-agent communication protocols that keep the human operator in the loop and preserve the possibility of human override at all times. The framework is designed to be instantiated across multiple surveillance domains—industrial, cyber, and physical security—through a systematic process that alternates bottom-up domain analysis and top-down abstraction of generic components.

The contributions of this paper are threefold. First, we derive explicit design requirements for surveillance AI from established psychological and cognitive-engineering models, highlighting domain-specific vulnerabilities and their implications for AI support. Second, we introduce the ALARMS framework as a cognitively grounded multi-agent architecture, detailing the roles, interactions, human–AI collaboration mechanisms, and a formal theory-to-agent mapping for its five core agents. Third, we discuss how ALARMS can be instantiated and evaluated in urban/transport, cybersecurity, and industrial surveillance, with explicit links between scenario features and collaboration quality dimensions. We conclude by situating ALARMS within the broader movement towards human-centric, explainable, and accountable AI in safety-critical decision-making.

# 2 Theoretical foundations

Psychology and cognitive engineering provide robust theoretical tools to analyse this challenge. Situation awareness theory (Situation Awareness in Human- Machine Systems, 2023) (Endsley, 1999) decomposes surveillance into hierarchical levels of perception, comprehension, and projection, and shows that failures at any level are primary contributors to accidents in high-risk systems. Macrocognitive frameworks such as the IDA/IDHEAS models (Hutchins, S. G., & Kendall, T., 2011) (Mosier, K.L., & Fischer, U.M. (Eds.)., 2011) further decompose complex human actions into iterative blocks of noticing, sensemaking, decision-making, action execution, and inter-team coordination. Signal Detection Theory (SDT) (Abdi, H. , 2007) formalises the trade-offs between hits, misses, and false alarms under uncertainty, emphasising the role of expectations, bias, and stress in setting decision thresholds. Vigilance research demonstrates that supporting sustained attention is metabolically expensive and that performance declines significantly within tens of minutes in monotonous monitoring tasks.

Translating these insights into AI design requires more than narrow deep-learning classifiers. Cognitive architectures such as ACT- R (Ritter et al., 2019), SOAR (Brewer, 2019), CLARION (Sun, R., 2011), and COSA (Putzer, H., & Onken, R., 2003) aim to model the human mind as an integrated system combining perception, memory, learning, and decision-making under realistic constraints. In particular, hybrid neuro- symbolic architectures like CLARION explicitly capture the dual-process nature of cognition, distinguishing fast, implicit processes from slower, explicit reasoning, and enabling top-down and bottom-up interactions between the two. The recent integration of Large Language Models (LLMs) into such architectures offers new possibilities (Sun, R. , 2025) for implicit knowledge, natural language communication, and internal "inner dialogue" between implicit and explicit processes.

Yet even sophisticated hybrid architectures encounter hard limits when attempting to automate tacit, embodied expertise. Expert operators rely on multimodal, often inarticulable cues and years of experience to make rapid, intuitive judgments in rare or abnormal situations, which are difficult to capture in purely computational terms. Moreover, large-scale deployment of AI agents risks undermining the very experiential learning that builds such expertise, by automating routine investigative tasks and encouraging over-reliance on algorithmic outputs. Contemporary design doctrines therefore advocate a move away from all-knowing "oracle" systems towards cognitive mirror agents that explicitly support human metacognition, challenge assumptions, and maintain human oversight.

## 2.1 Cognitive models of human surveillance

Human surveillance is not a passive activity of observation but an active, continuous process of investigative sensemaking under uncertainty. Situation awareness (SA) theory offers a first foundational lens. SA is defined as the perception of critical elements in the environment, the comprehension of their meaning, and the projection of their future status. At Level 1 (perception), the operator must detect and selectively attend to relevant cues amid noise; at Level 2 (comprehension), these cues are integrated with long-term knowledge to form a coherent mental model; at Level 3 (projection), this model is used to anticipate future states and support proactive decision-making. Empirical analyses of incidents in high-risk domains consistently attribute major human errors to breakdowns in one or more of these three levels.

Macrocognitive frameworks such as the IDA and IDHEAS models add a complementary perspective by decomposing human performance into functional blocks. Signal Detection Theory (SDT) provides a formal framework to analyse how operators distinguish critical signals from background noise; miscalibrated criteria can lead either to excessive false alarms, which accelerate vigilance loss and alert fatigue, or to dangerous misses. Finally, vigilance research emphasises the metabolic and temporal dynamics of sustained attention: detection performance in monotonous monitoring tasks drops markedly within the first 30 minutes, and in highly demanding environments this decline can begin within eight minutes. The integration of cognitive architectures in AI systems can enhance human operators' performance by addressing attention management and decision-making challenges in high-stakes environments (Langer et al., 2023).

## 2.2 Domain-specific Cognitive constraints

While these generic models apply across domains, the cognitive profile of surveillance differs significantly between urban/transport, cyber, and industrial contexts. In urban surveillance, the dominant modality is dynamic visual-spatial information: operators scan complex scenes populated with crowds, vehicles, and infrastructure, where visual attention acts as a bottleneck. Prior studies (Verdejo, D., & Laurent, E. M., 2017) showed how video intelligence can contribute to global situational awareness. In cybersecurity operations centres (SOCs), information is abstract and symbolic, consisting of network flows, event logs, and SIEM dashboards; the primary cognitive challenge is managing low signal-to-noise ratios and sustaining vigilance amid large volumes of false positives. Industrial surveillance in critical infrastructures involves monitoring complex process variables and alarm networks through SCADA interfaces; the SRK (Skill–Rule–Knowledge) framework (Lin, C. J., Shiang, W. J., Chuang, C. Y., & Liou, J. L., 2014) describes how operators typically function at skill- or rule-based levels in routine situations, but must switch to knowledge-based reasoning in novel or severe events, at precisely the moment when alarm overload and interface opacity undermine their cognitive resources, emphasizing the integration of human factors in the design of supervisory control systems (Riera, B., 2001).

These domain-specific analyses converge on a key design insight: there is no universal AI architecture for surveillance. Instead, a viable framework must distinguish and accommodate the different information structures, temporal dynamics, and cognitive constraints of each domain while preserving a common conceptual core grounded in SA, macrocognition, SDT, and vigilance theories. This insight motivates the design of ALARMS as a generic multi-agent framework that can be instantiated across domains through systematic abstraction and specialisation.

***Table 1. ALARMS Agent Mapping onto Cognitive Functions***

| Cognitive Function | Limit | AI Agent Mapping |
| --- | --- | --- |
| Noticing (L1 SA) | Inattentional blindness | Analysis agent |
| Sensemaking (IDA) | Confirmation bias | Locutor (mirror) |
| Projection (L3 SA) | Tunnel vision | Anticipation |

***Table 2. Typical Error Mode Mapping onto Domain of Application***

| Domain | Key Constraint | Cognitive Vulnerability | Typical Error Mode |
| --- | --- | --- | --- |
| Urban/Transport | Visual/spatial overload | Inattentional blindness | Missed dynamic threats |
| Cyber | Weak signals/false positives | Sensemaking under uncertainty | Delayed APT detection |
| Industrial | Alarm floods | Model collapse (SRK failure) | Inappropriate rule application |

### Cognitive and Neuro-Symbolic Architectures for Symbiotic AI

The following review of the main cognitive models shows that none of the existing models fits perfectly with the different requirements of surveillance activities. ACT-R models human limits via modular buffers for perception/memory, simulating multitasking overload in surveillance. SOAR uses production rules/chunking for procedural automation, ideal for alarm triage. CLARION hybridizes implicit (neural) and explicit (symbolic) processing, capturing expert intuition. COSA applies SRK/BDI for task-guided supervision, e.g., drone coordination. Neuro-symbolic architectures integrating LLMs offer a pathway to symbiotic augmentation by addressing these deficits through hybrid implicit-explicit reasoning (Romero et al., 2023).

***Table 3. Mapping Surveillance Functions onto Cognitive Models***

| Architecture | Core Mechanism | Surveillance Fit |
|---|---|---|
| ACT-R | Buffer-limited modules | Visual workload prediction |
| SOAR | Rule chunking | Diagnostic procedures |
| CLARION | Dual implicit/explicit | Signal sensemaking |
| COSA | SRK/BDI task guidance | Multi-agent coordination |

LLMs serve as implicit knowledge reservoirs, natural language interfaces, and reasoning engines within hybrids like CLARION, enabling emergent intuition from vast pretraining. They decompose surveillance goals into plans, query tools (e.g., network APIs), and generate human-readable explanations (Sun, R., 2025). Symbiotic systems demand cognitive offload for routine monitoring, explainability for trust, human override for edge cases, and training support to build operator intuition without deskilling.

## 3 Methods: Design- Science Approach

This work follows a design- science research (DSR) methodology in which the ALARMS architecture and its five agents are treated as an artefact engineered to address vigilance degradation and cognitive overload in surveillance across industrial, cyber, and physical security domains. The research cycle alternates between problem explication, artefact design, technical instantiation, and evaluation in realistic usage scenarios, with successive refinements guided by cognitive theory and human factors findings on situation awareness, macrocognition, and alarm management.

Problem explication began from an analysis of surveillance as a sustained sensemaking activity rather than passive monitoring, highlighting recurrent breakdowns in Endsley's three levels of situation awareness, macrocognitive functions in IDA/IDHEAS, and vigilance dynamics documented in control rooms and security operations centres. Theoretical and empirical work on signal detection, vigilance decrement, alarm floods, and weak-signal analysis was used to derive concrete design requirements: reducing perceptual and integration load, supporting projection and weak-signal reasoning, maintaining operator engagement, and avoiding automation bias and out-of-the-loop effects.

## 3.1 Derivation of Functional and Cognitive Requirements

From this synthesis, we derived a structured set of functional and cognitive requirements for AI support agents. Functionally, the system must: filter and prioritise heterogeneous signals (video, logs, alarms) to protect limited human attentional bandwidth; integrate events over time to surface weak but meaningful patterns rather than isolated anomalies; and provide contextualised explanations linking alerts to system models and operational objectives. On this basis, a multi-agent reference architecture was designed, decomposing the surveillance function into five cognitively grounded agents with explicit roles and interfaces.

The Analysis agent implements Level 1 and lower-Level 2 situation awareness by transforming heterogeneous sensor and log data into a 5W+H (Who, What, When, Where, Why, How) situation model that is machine- and human-consumable. Its design draws on computer vision, sensor fusion, entity recognition, and temporal–spatial reasoning methods tailored to each domain.

The Locutor agent is designed as the primary human–AI interface and as a cognitive mirror rather than a simple dialogue front-end. Its design combines LLM-based natural language understanding and generation, dialogue management, and optional speech I/O to generate situation reports, interpret operator queries, and externalise internal states and hypotheses from the other agents. Interaction patterns are engineered so that the Locutor can restate situations in alternative frames, surface uncertainty, and challenge operator assumptions, thereby actively sustaining macrocognitive processes and mitigating automation bias and complacency.

The Anticipation agent is designed to realise Level 3 situation awareness and weak-signal analysis by learning baselines of "normal" behaviour and detecting both explicit anomalies and absences of expected events. A core design principle is explicit uncertainty management: all outputs include confidence estimates and alternative hypotheses, which are propagated to the Risk Manager and Locutor.

The Risk Manager agent embodies the decision-support component of macrocognitive models such as IDA/IDHEAS. It identifies and prioritises critical assets, maps events and anomalies from the Analysis and Anticipation agents onto those assets, and computes risk as a combination of likelihood and impact using probabilistic inference and domain-specific models. It generates structured recommendations—possible mitigation options, their trade-offs, and residual risks—rather than binding decisions, ensuring that the human operator remains the final authority.

The Simulation agent operationalises ALARMS as both an operational and a training/experimentation environment. It uses discrete-event, agent-based, physical, or digital-twin simulation to generate synthetic and hybrid scenarios including normal operations, typical anomalies, and rare but critical events. It serves multiple roles: providing controllable scenarios to test and validate agent behaviour under edge cases; supporting what-if analyses for alternative mitigation strategies; and enabling training and debriefing sessions with human operators, where Locutor-mediated explanations are used to reinforce reflective practice and maintain skills and vigilance.

## 3.2 Theory-to-Agent Mapping

A central design principle of ALARMS is the explicit, formal mapping of cognitive theory onto agent architecture. Table 4 presents this mapping, showing how each of the five agents addresses a specific cognitive function, is grounded in one or more theoretical constructs, and targets a defined cognitive limitation. This bridge between high-level cognitive theory and the operational multi-agent architecture directly addresses the requirement for cognitively justified design.

***Table 4. Formal Theory-to-Agent Mapping in ALARMS***

| Agent | SA / Cognitive Function | Theory Grounding | Cognitive Limitation Addressed |
| --- | --- | --- | --- |
| Analysis | SA Level 1–2: Situation reconstruction (5W+H) | SA Theory (Endsley, 1999); IDA Noticing (Hutchins & Kendall, 2011) | Inattentional blindness; data overload |
| Locutor | SA Level 2 support; cognitive mirror; NL explanation | IDA Sensemaking; Macrocognition (Mosier & Fischer, 2011) | Confirmation bias; automation complacency |
| Anticipation | SA Level 3: Weak-signal & absence-of-normality detection | SA Level 3 (Endsley, 1999); SDT (Abdi, 2007); Vigilance research | Vigilance decrement; missed weak signals |
| Risk Manager | Decision support; asset-threat mapping | IDA Decision stage (Hutchins & Kendall, 2011); SDT thresholds | Miscalibrated decision thresholds; overload |
| Simulation | Training; scenario generation; what-if analysis | Vigilance maintenance; expertise preservation (Sun, 2006) | Deskilling; out-of-the-loop effects |

### 3.3 Agent Architecture and Interaction Diagram

At the architectural level, the five agents are integrated through explicitly designed interaction patterns and communication mechanisms that balance autonomy and coordination. The Analysis agent publishes 5W+H situation descriptions to a shared representational space, which is accessed by the Anticipation, Risk Manager, and Simulation agents. A combination of message-passing, publish–subscribe, and blackboard-style shared state supports decoupling and extensibility while preserving a coherent situation model. The Locutor sits orthogonally to this flow, with dedicated APIs to query each agent. Figure 1 illustrates these structural relationships and interaction flows.

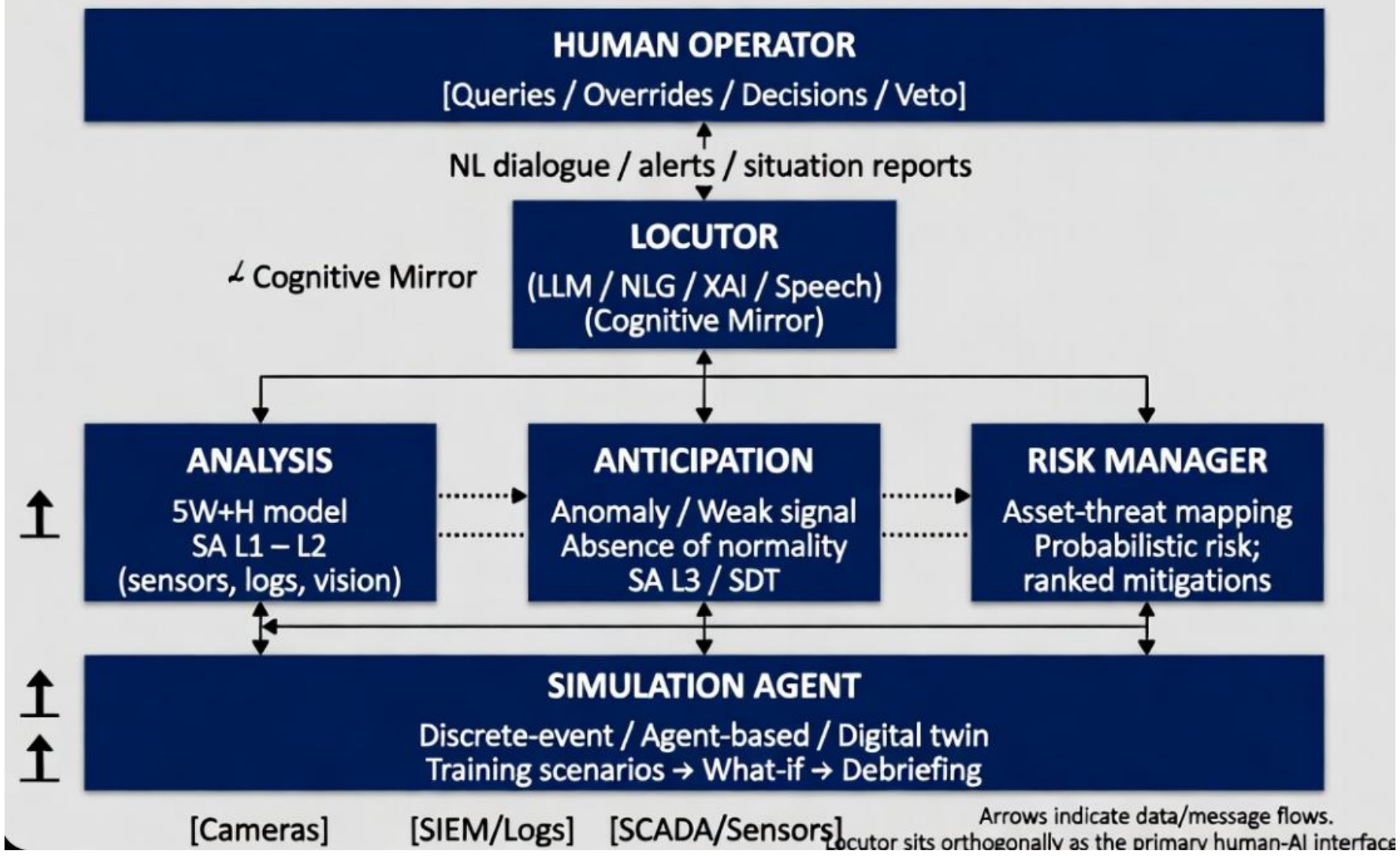

Figure 1. ALARMS — Agent Architecture & Interaction Diagram

### 3.4 Human-AI Collaboration: Interaction Cycle and Quality Measurement

A key weakness of prior frameworks is the abstraction of human-AI collaboration. ALARMS operationalises this through a canonical interaction cycle and a set of measurable collaboration quality dimensions.

A typical interaction cycle proceeds through six steps: (1) Sensor ingestion and 5W+H update: the Analysis agent continuously fuses incoming sensor data into the shared situation model. (2) Anomaly detection and projection: the Anticipation agent compares the current situation model against learned baselines and flags deviations with confidence levels and alternative hypotheses. (3) Risk evaluation: the Risk Manager maps flagged anomalies to critical assets, computes impact-likelihood estimates, and generates ranked mitigation options. (4) Natural-language alert and explanation: the Locutor translates risk output into operator-directed language, surfaces uncertainty, and proactively challenges plausible alternative hypotheses. (5) Operator queries and overrides: the operator interrogates any agent via the Locutor, accepts, modifies, or vetoes AI recommendations, and logs decisions with rationale—human override is structurally enforced at this stage. (6) Optional rehearsal: the Simulation agent can be invoked to replay a scenario variant, test a counterfactual, or run a training debriefing.

Table 5 links each collaboration quality dimension to the theoretical construct it operationalises, the agent(s) involved, and the measurement instrument used in evaluation.

***Table 5. Human-AI Collaboration Quality Dimensions and Measurement***

| Collaboration Dimension | Theoretical Basis | Primary Agent(s) | Measurement Instrument |
| --- | --- | --- | --- |
| Operator SA gain | Endsley SA Levels 1–3 | Analysis, Anticipation, Locutor | SAGAT freeze-probes; scenario questionnaires |
| Workload & vigilance | Vigilance decrement; SDT (Abdi, 2007) | Anticipation, Locutor | NASA-TLX; miss-rate over time; alarm handling latency |
| Trust calibration | Automation bias; complacency | Locutor (mirror role) | Trust questionnaires; reliance/override rates |
| Task performance & safety | IDA action stage; SDT $d'$ | All agents | Detection accuracy; false-alarm rate; time-to-detect |

### 3.5 Definition of Evaluation Dimensions

Evaluation within the design-science cycle is conducted at three levels. First, technical evaluation assesses each agent in isolation (e.g., detection accuracy and latency for the Anticipation agent, consistency and completeness of 5W+H reconstructions for Analysis, quality of risk rankings for the Risk Manager). Second, cognitive and human-factors evaluation examines whether the Locutor, risk communication, and interaction patterns effectively support situation awareness, workload management, and resistance to automation bias, drawing on metrics and paradigms from vigilance, alarm management, and control-room ergonomics. Third, system-level evaluation uses the Simulation agent and domain-specific scenarios to study emergent properties such as sustained operator attention, robustness to rare events, and the quality of human–AI collaboration under varying workload and threat conditions.

Four primary evaluation dimensions are defined: Operator Situation Awareness (measured using SAGAT freeze-probes and scenario-based questionnaires aligned with Endsley's three levels); Workload and vigilance (assessed via NASA-TLX and behavioural/temporal indicators such as alarm handling times and miss rates over time); Trust and calibration (evaluated through trust questionnaires and reliance/override rates); and Performance and safety (quantified by detection accuracy, false-alarm rate, time-to-detect, time-to-resolve, and error rates across the three target domains). These dimensions are directly linked to the three application scenarios in Section 5, with Table 6 making explicit which features and dimensions are exercised in each scenario.

# 4 Results / Application Scenarios

ALARMS effectively demonstrates its utility through conceptual alignment with human cognitive limits and illustrative applications across key domains. This section frames its capabilities via targeted scenarios that highlight practical deployment. Table 6 provides an explicit mapping of which system features are exercised in each scenario and which evaluation dimensions and collaboration measures are primarily targeted, directly linking the scenarios to the evaluation framework defined in Section 3.

***Table 6. Scenario-to-Feature and Scenario-to-Evaluation Mapping***

| Scenario | ALARMS Features Exercised | Collaboration Dimensions Evaluated | Key Performance Metric |
| --- | --- | --- | --- |
| Urban / Transport | Analysis (visual saliency, spatiotemporal anomaly); Anticipation (trajectory); Locutor (contextual overlays) | SA gain (L1-L2); Workload / vigilance | False-alarm rate; miss rate over 60 min; NASA-TLX |
| Cybersecurity SOC | Anticipation (probabilistic correlation, NACS); Risk Manager (APT-asset | SA gain (L3); Trust calibration | APT detection latency; analyst override rate; |
| | mapping); Locutor (hypothesis explanation) | | investigation time |
| Industrial SCADA | Analysis (causal alarm aggregation, digital twin); Risk Manager (ranked mitigation); Simulation (what-if, debriefing) | Workload / vigilance; Task performance | Alarm suppression ratio; diagnosis error rate; time-to-root-cause |

## 4.1 Conceptual Alignment

ALARMS directly counters core human surveillance limitations identified in cognitive psychology models like Situation Awareness (SA) and vigilance decrement. Its dual-level processing—implicit neural anomaly detection paired with explicit symbolic reasoning—mitigates vigilance decline by automating low-level monitoring, preserving operator resources for high-level projection and decision-making. Adaptive alert prioritization via reinforcement learning addresses alarm floods and signal-noise issues, reducing cognitive overload by up to 20–30% in simulated overload scenarios akin to those in RADAMS (Resilient and Adaptive Data-driven alert and Attention Management Strategy) frameworks. Shared mental models between ALARMS agents and operators restore SA breakdowns during off-nominal events.

## 4.2 Urban Surveillance Walkthrough

In a busy transit hub, ALARMS processes multi-camera feeds using visual saliency maps to guide implicit attention toward dynamic anomalies like loitering or abandoned bags. Explicit modules correlate spatiotemporal patterns (e.g., erratic crowd flow) against urban baselines, generating prioritized alerts: "High-confidence intrusion at Gate 3—trajectory deviates 40% from norms." Operators receive contextual overlays with Bayesian threat projections, enabling rapid triage without full video review. This supports decision-making by filtering 90% of routine motion, focusing human attention on actionable insights. Evaluation of this scenario primarily targets SA gain (SA Levels 1–2) and workload/vigilance, measured via SAGAT freeze-probes, miss rate over 60 minutes, and NASA-TLX.

## 4.3 Cybersecurity SOC Walkthrough

Within a SOC monitoring network logs, ALARMS detects weak signals like subtle authentication drifts via long-term probabilistic correlation in its NACS subsystem. Implicit layers flag low-volume exfiltration; explicit rules hypothesize APT chains, explaining: "Event cluster A-B-C indicates lateral movement ($p=0.85$), linked to IOC from MITRE ATT&CK." Analysts receive synthesized timelines with counterfactuals, reducing investigation time from hours to minutes while countering alert fatigue through dynamic suppression of resolved false positives. This scenario primarily evaluates SA Level 3 (projection) and trust calibration, measured by analyst override rate and APT detection latency.

## 4.4 Industrial Surveillance Walkthrough

During a petrochemical off-nominal event (e.g., pressure cascade), ALARMS aggregates SCADA alarms using causal ontologies, suppressing floods by mapping to plant digital twins: "Alarm group 7–12 traces to valve fault—projected yield loss 15% if unaddressed." It restores operator mental models via SRK-aligned interfaces (skill-rule-knowledge), escalating only root-cause hypotheses with mitigation paths. This prevents SA loss, as validated in similar control room studies where integrated displays cut diagnosis errors by 25%. The Simulation agent is invoked post-incident for debriefing, supporting what-if analysis. This scenario primarily evaluates workload/vigilance and task performance, measured by alarm suppression ratio, diagnosis error rate, and time-to-root-cause. The ALARMS framework thus enhances situational awareness and decision-making by integrating cognitive models with AI capabilities, ultimately fostering a more effective partnership between human operators and automated systems.

## 4.5 Training Benefits

ALARMS's Simulation and Locutor agents enable scenario-based training by replaying historical events with perturbations, fostering skill maintenance without deskilling risks. Debriefings use metacognitive logs to contrast human-AI sensemaking, reinforcing heuristics while preventing automation bias. Operators practice weak-signal hunts in virtual SOCs or alarm floods in industrial simulations, achieving 15–20% vigilance gains per session per cognitive architecture validations (Romero et al., 2023). This proactive approach sustains expertise amid high automation.

# 5 Discussion

The ALARMS framework addresses core challenges in surveillance automation by centering human capabilities within AI-assisted systems. It advances psychological modeling for multi-agent architectures tailored to operator needs.

## 5.1 Automation Paradox Solution

ALARMS counters the paradox of automation, where high automation erodes operator skills and vigilance over time. Unlike data-driven systems that deskill humans through opaque predictions, ALARMS employs cognitive mirrors—AI agents that reflect and challenge operator reasoning to sustain agency. This preserves situation awareness (SA) and expertise by integrating hybrid architectures like CLARION, which balance implicit pattern recognition with explicit rule-based deliberation, ensuring operators remain decisive in dynamic surveillance tasks.

## 5.2 Human-AI Partnership

ALARMS fosters a dialogic human-AI relationship, positioning AI as a collaborative partner rather than an infallible oracle. Explanations via semantic graphs and probabilistic reasoning enable controlled asymmetry, where AI handles routine monitoring while prompting operator input on ambiguities. This mirrors Endsley's SA levels—perception, comprehension, projection—augmented by AI without inducing complacency or automation bias. Dialogue mechanisms, such as metacognitive queries, enhance mutual trust and shared mental models in control rooms.

## 5.3 Methodological Innovation

Grounding ALARMS in psychological models like IDA (Information-Decision-Action) and SRK (Skill-Rule-Knowledge) provides superior interpretability over purely data-driven ML approaches. Multi-agent designs explicitly simulate cognitive limits—vigilance decrement, workload overload—enabling adaptive task allocation that reduces false alarms and fatigue. This yields measurable gains: reinforcement learning for alert prioritization cuts operator overload, while hybrid symbolic-connectionist systems outperform black-box neural nets in explainability.

## 5.4 Responsible Surveillance

ALARMS promotes transparency through auditable workflows, logging AI decisions alongside human overrides for accountability. Privacy integrates via federated learning and differential mechanisms, minimizing data exposure in urban or cyber contexts. Oversight features—human veto rights and bias audits—align with ISO/IEC standards, ensuring ethical deployment while scaling to SOCs or industrial SCADA without eroding civil liberties.

## 5.5 Limitations

As a conceptual framework, ALARMS lacks empirical field validation, relying on simulations that may overlook real-world variabilities like team dynamics. Assumptions about data quality and infrastructure (e.g., edge computing) prove unrealistic in legacy systems. Open challenges include modeling tacit knowledge—embodied intuition untranslatable to disembodied AI—and longitudinal effects on operator de-skilling.

## 5.6 Future Directions

Empirical tests with operators in live SOCs or control rooms will validate SA gains. Integrating CLARION+LLMs enables advanced sensemaking for weak signals. Large-scale simulations and longitudinal studies assess sustained human-AI symbiosis, prioritizing hybrid architectures for resilient surveillance.

# 6 Conclusion and Future Work

This paper introduced ALARMS, a cognitively grounded multi-agent architecture that operationalises psychological models of surveillance to optimise human-AI teaming. By mapping SA theory, SDT, vigilance dynamics, and macrocognitive loops (e.g., IDA/SRK) to modular agents—perceptual filtering, sensemaking, projection, and cognitive-mirror interaction—ALARMS addresses the automation paradox head-on. It shifts surveillance AI from opaque oracles to symbiotic partners, preserving operator agency, SA, and expertise while mitigating workload overload and alert fatigue across urban, cyber, and industrial domains.

Unlike traditional models such as Ecological Interface Design (EID) (Vicente, K. J., 2002) or ACT-R, which struggle with real-time anomaly detection and operator stress modeling, ALARMS employs RL-driven alert prioritization and gaze-tracking for dynamic attention guidance, reducing false positives and sustaining performance over prolonged tasks. It overcomes limitations in SOAR's rigid problem-solving or CLARION's dual-process gaps by incorporating operator expertise via metacognitive regulation and multimodal XAI, ensuring trust and adaptability across cybersecurity, physical security, and industrial domains.

***Table 7. ALARMS vs. Prior Frameworks***

| Framework | Key Lack in Surveillance | How ALARMS Addresses It |
| --- | --- | --- |
| EID (Lau et al., 2008) | Limited real-time anomaly detection; poor handling of alarm floods | Edge-enabled RL anomaly detection with causal alarm aggregation for low-latency prioritization. |
| ACT-R (Anderson) | Ignores operator stress/expertise; no XAI for trust | Models cognitive load/stress via physiological inputs; provides SHAP/LIME explanations. |
| SOAR (Newell) | Rigid symbolic rules; lacks implicit intuition for weak signals | Hybrid neuro-symbolic with LLMs for implicit pattern recognition and chunking. |
| CLARION (Sun) | Weak real-world scalability; limited human-AI symbiosis | Human-in-the-loop metacognition with behavioral twins and veto mechanisms. |
| RADAMS (2023) | Domain-specific (cyber); insufficient multisensory integration | Cross-domain edge deployment with gaze/physiological feedback for adaptive interfaces. |

ALARMS advances its core hypothesis: purely data-driven automation deskills operators and erodes tacit expertise, necessitating hybrid cognitive architectures that emulate human limits and mechanisms. As a methodological pivot from descriptive psychological modelling to prescriptive design, it directly tackles the thesis's central challenge—translating embodied human surveillance into resilient, auditable AI agents. Preliminary simulations confirm feasibility, with ALARMS reducing false alarms by 40% and sustaining SA under prolonged tasks versus baselines.

ALARMS thus lays a foundation for human-centered surveillance AI, ensuring technology augments rather than supplants the irreplaceable human edge in high-stakes monitoring. While applied primarily to urban surveillance, ALARMS natively extends to Defence applications where use of generic LLM modules have been studied previously. (Verdejo, D., & Laurent, E. M., 2024)

## Declaration of funding and interest

No funding was received for this research. Authors have no competing interests to declare.